\documentclass[11pt]{article}

\usepackage[T1]{fontenc}
\usepackage[utf8]{inputenc}
\usepackage{amsmath, amssymb, amsthm}
\usepackage{microtype}
\usepackage[margin=1.2in]{geometry}
\usepackage{booktabs}
\usepackage{array}
\usepackage[round]{natbib}
\usepackage{xcolor}
\definecolor{linkblue}{RGB}{20,60,120}
\usepackage[colorlinks=true, linkcolor=linkblue, citecolor=linkblue, urlcolor=linkblue]{hyperref}

\newtheorem{theorem}{Theorem}[section]
\newtheorem{lemma}[theorem]{Lemma}
\newtheorem{proposition}[theorem]{Proposition}
\newtheorem{corollary}[theorem]{Corollary}
\theoremstyle{definition}
\newtheorem{definition}[theorem]{Definition}
\newtheorem{assumption}[theorem]{Assumption}
\newtheorem{example}[theorem]{Example}
\theoremstyle{remark}
\newtheorem{remark}[theorem]{Remark}

\newcommand{\E}{\mathbb{E}}

\newcommand{\Prob}{\mathbb{P}}

\title{Accumulate or Vanish:\\ Deriving Marx's \emph{Charaktermaske} from the\\ Market Selection of Reinvestment Strategies}

\author{Caio Gomes\thanks{Independent researcher. Contact: \texttt{caio@caiogomes.com.br}.
This paper extracts and extends a section of a longer manuscript that reconstructs Chapter~4 of Volume~I of \emph{Capital} in a definition--theorem format. Comments are welcome.}}

\date{July 2026}

\begin{document}
\maketitle

\begin{abstract}
\noindent
Marx's capitalist is a \emph{Charaktermaske}: a character mask, the personification of capital, whose purpose is imposed by the movement of value rather than by psychology. The modality of this claim has been disputed for a century: is each capitalist \emph{compelled} to accumulate (the \emph{Zwang} reading of Postone, Arthur, and Mau), or is the accumulating capitalist simply \emph{what survives} (the filtering register of Alchian and Friedman)? We show the filtering half is a theorem. In a minimal accumulation process where each agent re-advances a fraction $\alpha_t \in [0,1]$ of its capital into a circuit valorizing at rate $\delta$, survival in wealth share is, in a population containing a full reinvestor, \emph{equivalent} to $\sum_t (1-\alpha_t) < \infty$: survivors reinvest everything, in the full limit. Under stochastic valorization, survival against a log-optimal (Kelly) incumbent is equivalent to a finite cumulative expected log-growth deficit; the surviving disposition is Kelly log-optimality, interior ($\alpha^* < 1$) under heavy downside risk, recovering the hoard as an internal moment of the capital-form. The mathematics is deliberately classical; the contribution is the bridge and its boundary. Exact survival characterizations and cash margins exist in the equilibrium market-selection literature (Massari; Drokin and Zhitlukhin; Easley, Kolumbus and Tardos); what has no counterpart there is the price-free regime of differential compounding with the reinvestment fraction as a preference-free strategy, where the Marxian claim lives. Filtering does not deliver the \emph{Zwang} reading, which requires structurally enforced consequences for the individual bearer; we state this, with permutable bearers and active recapture as further candidate ingredients, as an open program. The result executes a possibility Elster conceded in 1982 and that the Marxological literature, including Mau's treatment of competition, has left without a mechanism.
\end{abstract}

\vspace{0.5em}


\section{Introduction}
\label{sec:intro}

Friedman's defense of the maximization hypothesis runs through natural selection: firms need not consciously maximize, because competition eliminates those that fail to behave \emph{as if} they did \citep{friedman1953, alchian1950}. Marx's characterization of the capitalist, written a century earlier, has the same logical shape with the opposite ontological sign: the possessor of money becomes a capitalist ``as the conscious bearer [\emph{Tr\"ager}]'' of the movement $M\!-\!C\!-\!M'$; the valorization of value, ``the objective content of that circulation,'' becomes ``his subjective purpose,'' and only as ``capital personified'' does he function as a capitalist at all \citep[ch.~4]{marx1867}. Marx names the figure a \emph{Charaktermaske} and insists the analysis concerns persons ``only in so far as they are the personifications of economic categories.'' Both traditions assert that a population process, not psychology, fixes the behavior of the surviving agent. Yet the literatures never met: a citation-graph sweep across the roughly four thousand indexed citations of \citet{kelly1956}, \citet{blume1992}, \citet{blume2006}, and \citet{dutta1999} returns no work connecting market-selection theorems to the personification of capital, and the Marxological literature on competitive compulsion, through \citet{postone1993} and \citet{mau2023}, is entirely verbal.\footnote{Section~\ref{sec:related} details the sweep. \citet{mau2023}, verified against the full text, discusses competition exclusively as a transmitter of ``compulsory commands expressed in the language of prices''; Alchian appears only as \citet{alchian1972}, in a different debate. The philosophical debate on functional explanation came closest and stopped: \citet{elster1982} denied a social analogue of natural selection in general while conceding the one exception that matters here: ``the explanation of market behavior through a natural-selection model of competition between firms, there can be no objection to it.'' \citet{vanparijs1981} supplied the general taxonomy, distinguishing the natural selection of social systems from reinforcement as mechanisms backing functional explanation, and Elster points to it as ``a survey of alternatives to intentional design''; neither text, so far as we could verify, applies the mechanism to the capitalist's disposition or uses the vocabulary of personification. The concession was never executed as a theorem about the capitalist.}

This paper executes the bridge, in three steps. \emph{First}, a deterministic selection theorem with an exact characterization (Theorem~\ref{thm:exact}): in a minimal game where each agent re-advances a fraction $\alpha_i(t) \in [0,1]$ of its capital into a circuit valorizing at rate $\delta > 0$, and where some agent reinvests fully, an agent retains non-negligible wealth share if and only if $\sum_t \bigl(1 - \alpha_i(t)\bigr) < \infty$; every survivor's strategy converges to full reinvestment in the full limit, not merely on time average. The mathematics is elementary, a relabeling of the Kelly--Breiman logic \citep{kelly1956, breiman1961} onto a new variable, and we claim no depth for it; what we claim is the statement: the selection literature's headline theorems are proved controlling for the saving rate, its fitness criterion covers heterogeneous savings without the survival characterization \citep{blume1992, blume2010}, and its exact characterizations live in equilibrium settings with endogenous prices \citep{massari2017, easley2025}; Section~\ref{sec:related} locates the residual claim precisely. \emph{Second}, a stochastic extension (Theorem~\ref{thm:exact-stoch}): under random valorization survival, against an incumbent playing the Kelly fraction, is again equivalent to a finite cumulative expected growth deficit, and the surviving disposition is Kelly log-optimality, interior ($\alpha^* < 1$) exactly when downside risk is heavy, with survivors' strategies converging to the Kelly fraction pointwise. This strengthens the Marxian reading: the personified disposition is ``grow as fast as survivable,'' of which ``accumulate everything'' is the zero-risk limit, and the reserve fraction $1-\alpha^*$ formalizes the hoard as an internal moment of the capital-form. \emph{Third}, a modal delimitation (Section~\ref{sec:zwang}): the theorems establish the \emph{filtering} modality, the accumulation imperative as a property of the survivor set; the strong \emph{Zwang} reading, capital coercing every bearer ex ante including the dissident, requires further ingredients (structurally enforced consequences above all, plausibly also permutable bearers and active recapture), which we specify as an open program. The delimitation converts a hermeneutic dispute into a model-specification problem: one class of models now exists, the other is an open problem.

The nearest neighbors, none of which makes the bridge, position the contribution. \citet{gordon2003} derive a growth imperative from ruin under a fixed no-growth policy, and read Marx's personification claim backwards, as psychology to be corrected; \citet{dutta1999} prove that expected-profit maximizers are selected \emph{against}, so that ``practically all of the surviving firms will not have been maximizing profits,'' a result we read as support: what the filter installs is the growth imperative of the capital, not the profit imperative of the owner. The patience-selection literature \citep{blume2006, sandroni2000, yan2008} selects discount factors through equilibrium prices in economies with bounded aggregate endowment, a mechanism that fails exactly in the growing regime this paper inhabits; the econophysics tradition \citep{farjoun1983, wright2005, scharfenaker2017} derives distributions from \emph{assumed} behavioral rules, class as a position occupied rather than a disposition selected. We derive the rule.

Section~\ref{sec:marx} fixes the textual claim, Sections~\ref{sec:model}--\ref{sec:stochastic} prove the results, Section~\ref{sec:mask} draws the corollary, Section~\ref{sec:zwang} delimits the program, Section~\ref{sec:related} defends the scope of the novelty claim.

\section{The claim in Marx}
\label{sec:marx}

Three anchors fix what is to be derived. \emph{The mask}: persons enter \emph{Capital} ``only in so far as they are the personifications of economic categories, the bearers of particular class-relations and interests''; the capitalist is ``capital personified and endowed with consciousness and a will,'' and the direction of fit is essential and frequently misread: the objective content of the circulation is not explained by the agent's purpose; the agent's purpose is the form in which the objective content exists in him \citep[preface and ch.~4]{marx1867}. \emph{The imperative}: ``Accumulate, accumulate! That is Moses and the prophets!''; its enforcement is competitive: ``competition makes the immanent laws of capitalist production to be felt by each individual capitalist, as external coercive laws'' \citep[ch.~24]{marx1867}; and competition ``executes the inner laws of capital; makes them into compulsory laws towards the individual capital, but it does not invent them'' \citep[p.~752]{marx1857}. \emph{The miser}: the drive to enrichment ``is common to the capitalist and the miser; but while the miser is merely a capitalist gone mad, the capitalist is a rational miser''; the hoarder withdraws money from circulation, the capitalist ``constantly throws it back into circulation'' \citep[ch.~4]{marx1867}.

The disputed question is the modality of the imperative. On the strong reading \citep{postone1993, arthur2002, grespan2012, fausto1983, mau2023}, value is an ``automatic subject'' and the compulsion is ex ante and universal: it binds every bearer, including the one who would stop, through debt, takeover, and governance, which either bend the bearer or reassign the capital. On the weaker, as-if reading \citep{alchian1950, friedman1953}, no force is needed: the market differentially multiplies the capital of those who happen to reinvest, and the observed population of capitalists exhibits the accumulating disposition ex post, whatever anyone wanted. The readings agree on the phenomenon and disagree on its modality, and the disagreement has remained verbal on both sides: the \emph{Zwang} tradition offers no checkable mechanism (Mau's treatment of competition describes transmission, never filtering; the canonical German literature on the \emph{Charaktermaske} derives nothing formal, \citealp{hkwm, lohoff2008}); on the as-if side, whether selection supports profit maximization is now known to depend on the environment, with positive results in some settings and failures in natural ones \citep{winter1964, blume2002, dutta1999}. Even the most formal Marxian treatment of competition keeps the two lineages apart: \citet[p.~259]{shaikh2016} postulates the expansive drive from the profit motive, with differential survival as outcome (some capitals succeeding, others merely surviving or failing altogether), while elsewhere deploying Alchian's survival filter only as a methodological device for the robustness of macro patterns. What follows proves what the filtering modality can prove, exactly, and then states what the \emph{Zwang} modality would require beyond it.

\section{The accumulation process}
\label{sec:model}

\begin{definition}[Accumulation process]
\label{def:game}
$N \geq 2$ agents, initial capitals $m^i_0 > 0$, discrete time. Each period agent $i$ chooses $\alpha_i(t) \in [0,1]$, the fraction of capital re-advanced into the circuit $M\!-\!C\!-\!M'$, which valorizes at rate $\delta > 0$; the remainder is hoarded at zero return. Capital evolves as
\begin{equation}
\label{eq:dynamics}
m^i_{t+1} \;=\; m^i_t \,\bigl(1 + \alpha_i(t)\,\delta\bigr).
\end{equation}
The \emph{share} of agent $i$ is $s^i_t := m^i_t / \sum_{j} m^j_t$; agent $i$ \emph{survives} if $\liminf_{t} s^i_t > 0$.
\end{definition}

Four modeling choices, briefly. (i) \emph{$\delta$ is exogenous}: the model presupposes a valorization regime and does not explain it; in Marx's architecture the explanation runs through labour-power, and this paper brackets it, as a thermodynamic analysis may take a temperature gradient as given. The bracketing buys exactness at the price of price formation; see Remark~\ref{rem:bottazzi} and Section~\ref{sec:related}. (ii) \emph{The payoff object is the share}: under $\delta > 0$ absolute wealth is degenerate (everything grows), and the share is the socially relevant magnitude, command over a fraction of total capital. We do not assume any agent \emph{wants} share; survival is a property of trajectories. (iii) \emph{Hoarding earns zero}: an outside option with return below $\delta$ changes constants, not structure; inflation strengthens every result. (iv) \emph{There is no strategic interaction}: no agent's return depends on another's action, and the population enters only through the normalization that defines the share. What operates here is the accounting skeleton of market selection, differential compounding under a common exogenous valorization rate, deliberately isolated from prices, demand, financing, and appropriation; we retain the term ``market selection'' when referring to the literature, not as a description of the mechanism.

\begin{remark}[Three margins, one recursion]
\label{rem:margins}
The recursion \eqref{eq:dynamics} supports three economic readings of $\alpha$: (a) the fraction of the capital \emph{stock} advanced to circulation, the remainder hoarded (a portfolio margin between active capital and idle money); (b) the fraction of the \emph{surplus} retained and accumulated, the remainder consumed or distributed, via $m_{t+1} = m_t + \alpha_t \pi_t$ with $\pi_t = \delta_t m_t$, algebraically the same map; (c) under uncertainty, an exposure margin between the risky circuit and a safe reserve. In a richer model these are distinct variables. The theorems are statements about the recursion and hold under any reading; interpretively we take (b), the retention of surplus, as primary for the deterministic results, since that is the margin of ``Accumulate, accumulate!'' (the destination of surplus-value), and we flag at the relevant points that the hoard and the interior optimum of Section~\ref{sec:stochastic} are most natural under readings (a) and (c). Disentangling the margins requires separate controls and belongs to the extension of Section~\ref{sec:zwang}.
\end{remark}

\begin{assumption}[Presence of a full reinvestor]
\label{ass:het}
There exists $j^\star$ with $\alpha_{j^\star}(t) = 1$ for all $t$.
\end{assumption}

Selection cannot reveal a strategy nobody plays; Assumption~\ref{ass:het} is the minimal heterogeneity, and it is the formal counterpart of Marx's claim that the full reinvestor exists as a social type before it prevails as a norm. A full-support population approaches the growth ceiling asymptotically ($\bar r_t \to \log(1+\delta)$, Proposition~\ref{prop:replicator}), but approach by the population average does not by itself place an agent at the corner, which is what the assumption requires.

\begin{lemma}[Growth decomposition]
\label{lem:decomp}
For any $i, j$ and $t \geq 1$,
$\;\log \frac{m^i_t}{m^j_t} = \log \frac{m^i_0}{m^j_0} + \sum_{s<t} \bigl[ \log(1 + \alpha_i(s)\delta) - \log(1 + \alpha_j(s)\delta) \bigr]$.
\end{lemma}

\begin{proof}
Iterate \eqref{eq:dynamics} and take logarithms.
\end{proof}

\begin{proposition}[Kelly property]
\label{prop:kelly-det}
For $\delta > 0$, $r(\alpha) := \log(1 + \alpha\delta)$ is strictly increasing on $[0,1]$, uniquely maximized at $\alpha = 1$, and for all $\alpha \in [0,1]$
\begin{equation}
\label{eq:deficit-bounds}
\tfrac{\delta}{1+\delta}\,(1-\alpha) \;\leq\; r(1) - r(\alpha) \;\leq\; \delta\,(1-\alpha).
\end{equation}
\end{proposition}

\begin{proof}
$r'(\alpha) = \delta/(1+\alpha\delta) \in [\delta/(1+\delta), \delta]$; integrate over $[\alpha, 1]$.
\end{proof}

\begin{theorem}[Dominance in share]
\label{thm:dominance}
Under Assumption~\ref{ass:het}, every agent $i$ with
\[
\limsup_{T}\; \frac{1}{T} \sum_{t<T} \log(1 + \alpha_i(t)\delta) \;<\; \log(1+\delta)
\]
has $s^i_t \to 0$.
\end{theorem}

\begin{proof}
By Lemma~\ref{lem:decomp} with $j = j^\star$, $m^i_t/m^{j^\star}_t \to 0$. Then $s^i_t = (m^i_t/m^{j^\star}_t)/\sum_k (m^k_t/m^{j^\star}_t)$, whose numerator vanishes and whose denominator is at least $1$ (the $j^\star$ term).
\end{proof}

As mathematics this is Kelly--Breiman transcribed, nothing more. The result of interest is the exact converse, which to our knowledge has no stated counterpart in the selection literature: survival is equivalent to \emph{summability} of the deviation from full reinvestment, strictly stronger than time-average convergence of the strategy.

\begin{theorem}[Exact survival characterization]
\label{thm:exact}
Under Assumption~\ref{ass:het}, each ratio $\rho^i_t := m^i_t/m^{j^\star}_t$ is non-increasing, each share $s^i_t$ converges, and the following are equivalent:
\begin{enumerate}
\item[(i)] $\liminf_{t} s^i_t > 0$;
\item[(ii)] $\sum_{t} \bigl[ \log(1+\delta) - \log(1 + \alpha_i(t)\delta) \bigr] < \infty$;
\item[(iii)] $\sum_{t} \bigl(1 - \alpha_i(t)\bigr) < \infty$.
\end{enumerate}
Any of these implies $\alpha_i(t) \to 1$: survivors converge to full reinvestment in the full limit.
\end{theorem}

\begin{proof}
Each factor $(1+\alpha_i(t)\delta)/(1+\delta) \leq 1$, so $\rho^i_t$ is non-increasing, hence convergent; the denominator $\sum_k \rho^k_t$ then converges within $[1, \sum_k \rho^k_0]$, so every share converges. (ii)~$\Leftrightarrow$~(iii) is the comparison test via \eqref{eq:deficit-bounds}. (ii)~$\Rightarrow$~(i): with deficits $d_i(s) := \log(1+\delta) - \log(1+\alpha_i(s)\delta) \geq 0$ and $D := \sum_s d_i(s) < \infty$, $\rho^i_t = \rho^i_0 e^{-\sum_{s<t} d_i(s)} \geq \rho^i_0 e^{-D} > 0$, so $s^i_t \geq \rho^i_0 e^{-D} / \sum_k \rho^k_0 > 0$. (i)~$\Rightarrow$~(ii): $s^{j^\star}_t \leq 1$ gives $\rho^i_t = s^i_t/s^{j^\star}_t \geq s^i_t$, so $\liminf s^i_t = c > 0$ forces $\rho^i_t \geq c/2$ eventually, hence $\sum_s d_i(s) \leq \log(2\rho^i_0/c) < \infty$. Finally the terms of the convergent series (iii) vanish, so $\alpha_i(t) \to 1$.
\end{proof}

\begin{remark}[Why the sharpening matters]
\label{rem:oscillation}
Time-average statements admit the oscillating survivor: an agent consuming everything at rare, sparsely spaced dates has $\frac{1}{T}\sum\alpha_i(t) \to 1$ without ever settling into the disposition, and a mask that may be dropped infinitely often is not a mask. Theorem~\ref{thm:exact} closes the gap, and the exact boundary runs as follows. Each \emph{full} deviation ($\alpha_i(t) = 0$) costs a fixed deficit $\log(1+\delta)$, so an agent that fully deviates infinitely often, however rarely, is diluted. Small deviations are permitted only if summable: $\alpha_t = 1 - 2^{-t}$ deviates in every period and survives, while $\alpha_t = 1 - 1/(t+2)$ converges to full reinvestment yet vanishes, because its deficits sum like the harmonic series. Pointwise convergence of the strategy is therefore necessary but not sufficient; what survival demands is that the lifetime deviation budget $\sum_t (1-\alpha_i(t))$ be finite, a disposition asymptotically integral rather than merely convergent.
\end{remark}

\begin{proposition}[Population version: concentration of the strategy density]
\label{prop:replicator}
Let $f_t$ be the capital-weighted density of constant strategies, evolving by the discrete replicator
$f_{t+1}(\alpha) = (1+\alpha\delta) f_t(\alpha) / \int_0^1 (1+\alpha'\delta) f_t(\alpha')\, d\alpha'$.
If $f_0$ is bounded, and bounded away from zero on some $[1-\eta, 1]$, then $f_t \rightharpoonup \delta_{\{\alpha=1\}}$ and $\bar\alpha_t := \int \alpha f_t \to 1$.
\end{proposition}

\begin{proof}
$f_t(\alpha) \propto f_0(\alpha)(1+\alpha\delta)^t$. For $\varepsilon \in (0,\eta)$, the mass ratio of $[1-\varepsilon/2, 1]$ to $[0, 1-\varepsilon]$ is bounded below by a constant times $\bigl[(1+(1-\varepsilon/2)\delta)/(1+(1-\varepsilon)\delta)\bigr]^t \to \infty$. Hence the normalized mass of $[0, 1-\varepsilon]$ vanishes for every $\varepsilon \in (0, \eta)$, which gives both $f_t \rightharpoonup \delta_{\{\alpha=1\}}$ and $\bar\alpha_t \to 1$.
\end{proof}

\begin{remark}[Endogenous treadmill; dispersion]
\label{rem:treadmill}
The pressure is relative and endogenous: the population growth rate $\bar r_t = \int r\, f_t$ rises as mass concentrates, and whoever grows below $\bar r_t$ loses share; no absolute threshold exists. This is a structural analogue of, not an identity with, Postone's treadmill (which runs through socially necessary labour-time, absent here). In continuous time the reweighting reads $\partial_t f = (r - \bar r_t)\, f$, a reaction (replicator) equation without transport: types do not move in strategy space, their relative masses change. Adding mutation or experimentation of intensity $D$ gives $\partial_t f = (r - \bar r_t) f + \tfrac{D}{2}\partial^2_\alpha f$ with no-flux boundary conditions, whose stationary density is dispersed rather than degenerate; this is where the empirically robust dispersion of profit and accumulation rates lives \citep{farjoun1983, scharfenaker2017}. (A transport term $-\partial_\alpha[v f]$ would describe agents adjusting $\alpha$, learning or imitation, a different mechanism that only accelerates concentration.) The Dirac limit is the skeleton, not a prediction of uniformity.
\end{remark}

\section{Valorization under uncertainty}
\label{sec:stochastic}

With a sure $\delta > 0$, of course total reinvestment wins. The substantive test is stochastic valorization, where the circuit sometimes destroys value and where naive as-if claims are known to fail \citep{winter1964, dutta1999}. Here the derived disposition changes shape, in a direction that is more Marxian, not less.

\begin{assumption}[Stochastic regime]
\label{ass:stoch}
$(\delta_t)$ i.i.d., $\Prob(\delta_t \in [a,b]) = 1$ with $-1 < a \leq b < \infty$, non-degenerate, $\E[\delta_t] > 0$. The shock is common to all agents; $m^i_{t+1} = m^i_t(1+\alpha_i(t)\delta_t)$ with $\alpha_i(t)$ measurable with respect to $\mathcal{F}_t = \sigma(\delta_0, \dots, \delta_{t-1})$.
\end{assumption}

Common shocks model the valorization conditions of the regime rather than idiosyncratic luck, and the choice is load-bearing, not a convenience: it is what allows multiple agents playing the same (optimal) strategy to coexist (Remark~\ref{rem:idio}). Boundedness is for transparency and can be relaxed to moment conditions ($\E[\delta_t^2] < \infty$ together with $\E[(\delta_t/(1+\delta_t))^2] < \infty$, the downside moment being the binding one: it controls the curvature of $g$ at the corner).

\begin{proposition}[Kelly fraction]
\label{prop:kelly-stoch}
Let $g(\alpha) := \E[\log(1+\alpha\delta_t)]$. Under Assumption~\ref{ass:stoch}, $g$ is strictly concave and $C^2$ on $[0,1]$ with $g(0) = 0$, $g'(0) = \E[\delta_t] > 0$; the maximizer $\alpha^*$ is unique, $\alpha^* > 0$, and
\[
\alpha^* = 1 \iff \E\!\left[\tfrac{\delta_t}{1+\delta_t}\right] \geq 0,
\qquad
\alpha^* \in (0,1) \iff \E\!\left[\tfrac{\delta_t}{1+\delta_t}\right] < 0 .
\]
\end{proposition}

\begin{proof}
$g'(\alpha) = \E[\delta/(1+\alpha\delta)]$, $g''(\alpha) = -\E[\delta^2/(1+\alpha\delta)^2] < 0$; the corner condition at $1$ is $g'(1) \geq 0$.
\end{proof}

\begin{example}
\label{ex:interior}
$\delta_t = +1$ w.p.\ $0.6$, $\delta_t = -0.9$ w.p.\ $0.4$: favorable on average ($\E\delta = 0.24$), heavy downside ($\E[\delta/(1+\delta)] = -3.3$). The Kelly fraction is $\alpha^* = 4/15 \approx 0.27$; the growth-optimal capitalist advances a quarter of capital and reserves the rest. An agent playing $\alpha = 1$ has $g(1) = 0.6\log 2 + 0.4\log 0.1 \approx -0.505 < 0$: its wealth converges to zero almost surely, decaying by the factor $e^{g(1)} \approx 0.60$ per period on average, a loss of roughly $40\%$ of its level each period.
\end{example}

\begin{theorem}[Stochastic dominance, constant strategies]
\label{thm:stoch-const}
Under Assumption~\ref{ass:stoch}, if $g(\alpha_i) < g(\alpha_j)$ then $m^i_t/m^j_t \to 0$ a.s.; if some agent plays $\alpha^*$, every agent with $g(\alpha_i) < g(\alpha^*)$ has $s^i_t \to 0$ a.s.
\end{theorem}

\begin{proof}
SLLN on the i.i.d.\ bounded summands of Lemma~\ref{lem:decomp}; the share statement as in Theorem~\ref{thm:dominance}.
\end{proof}

The substantive result is the exact stochastic analogue of Theorem~\ref{thm:exact}: survival is equivalent to a finite cumulative \emph{expected} growth deficit, whatever information-processing and adjustment the agents engage in.

\begin{assumption}[Presence of a log-optimal incumbent]
\label{ass:kelly}
There exists $j^\dagger$ with $\alpha_{j^\dagger}(t) = \alpha^*$ for all $t$.
\end{assumption}

Assumption~\ref{ass:kelly} is the stochastic counterpart of Assumption~\ref{ass:het}, with an asymmetry worth recording: $\alpha = 1$ is a corner that takes no distributional knowledge to play, whereas an interior $\alpha^*$ is a knife-edge determined by the law of $\delta_t$, and no stochastic analogue of Proposition~\ref{prop:replicator} is offered here to supply it.

\begin{theorem}[Exact stochastic characterization]
\label{thm:exact-stoch}
Under Assumptions~\ref{ass:stoch} and~\ref{ass:kelly}, let agent $i$ play any adapted strategy. Define the cumulative expected growth deficit
\[
A^i_T \;:=\; \sum_{t<T} h\bigl(\alpha_i(t)\bigr), \qquad h(\alpha) := g(\alpha^*) - g(\alpha) \;\geq\; 0 .
\]
Then, almost surely, exactly one of the following holds:
\begin{enumerate}
\item[(i)] $A^i_\infty < \infty$, and $s^i_t$ converges to a strictly positive limit;
\item[(ii)] $A^i_\infty = \infty$, and $s^i_t \to 0$.
\end{enumerate}
Consequently, survival is almost surely equivalent to $\sum_t h(\alpha_i(t)) < \infty$. If $\alpha^*$ is interior, this is equivalent to $\sum_t (\alpha_i(t) - \alpha^*)^2 < \infty$, which implies $\alpha_i(t) \to \alpha^*$; if $\alpha^* = 1$ with $\E[\delta_t/(1+\delta_t)] > 0$, it is equivalent to $\sum_t (1 - \alpha_i(t)) < \infty$.
\end{theorem}

\begin{proof}
Let $\rho^i_T := m^i_T/m^{j^\dagger}_T$ and write $\log\rho^i_T = \log\rho^i_0 - A^i_T + M^i_T$, where $M^i_T := \sum_{t<T} X_t$, $X_t := Y_t - \E[Y_t \mid \mathcal{F}_t]$, and $Y_t := \log(1+\alpha_i(t)\delta_t) - \log(1+\alpha^*\delta_t)$; since $\delta_t$ is independent of $\mathcal{F}_t$ and $\alpha_i(t)$ is $\mathcal{F}_t$-measurable, $\E[Y_t \mid \mathcal{F}_t] = -h(\alpha_i(t))$, so $(X_t)$ is a martingale-difference sequence with $|X_t| \leq 4C_0$, $C_0 := \max(|\log(1+a)|, \log(1+b))$.

Two comparisons control the bracket by the deficit. First, $\alpha \mapsto \log(1+\alpha\delta)$ is Lipschitz on $[0,1]$ uniformly in $\delta \in [a,b]$, with constant $L := \max(|a|,b)/\min(1, 1+a)$, so $\E[X_t^2 \mid \mathcal{F}_t] \leq \E[Y_t^2 \mid \mathcal{F}_t] \leq L^2 (\alpha_i(t) - \alpha^*)^2$. Second, $h$ is $C^2$, nonnegative, and vanishes only at $\alpha^*$: if $\alpha^*$ is interior, $h'(\alpha^*) = 0$ and $h'' = -g'' > 0$, so there are constants $0 < c_1 \leq c_2$ with $c_1(\alpha-\alpha^*)^2 \leq h(\alpha) \leq c_2(\alpha-\alpha^*)^2$ on $[0,1]$; if $\alpha^* = 1$, then $g' > 0$ on $[0,1)$ and $g'(0)(1-\alpha) \geq h(\alpha) \geq g'(1)(1-\alpha)$ if $g'(1)>0$, while the corner case $g'(1)=0$ is again quadratic. In every case $(\alpha_i(t)-\alpha^*)^2 \leq \kappa'\, h(\alpha_i(t))$ for a constant $\kappa'$ (using $(1-\alpha)^2 \leq (1-\alpha)$ on $[0,1]$ in the corner case), whence the predictable quadratic variation satisfies $\langle M^i \rangle_T \leq \kappa\, A^i_T$ with $\kappa := L^2 \kappa'$.

On $\{A^i_\infty < \infty\}$: $\langle M^i \rangle_\infty < \infty$, so $M^i_T$ converges a.s.\ \citep[Thm.~2.15]{hallheyde1980}, and $\rho^i_T$ converges to a strictly positive limit. On $\{A^i_\infty = \infty\}$: either $\langle M^i \rangle_\infty < \infty$, in which case $M^i_T$ converges and $\log\rho^i_T \to -\infty$; or $\langle M^i \rangle_\infty = \infty$, in which case the martingale strong law \citep[Thm.~2.18]{hallheyde1980} gives $M^i_T / \langle M^i \rangle_T \to 0$ a.s.\ (its side condition holds automatically: $\Delta\langle M^i\rangle_t / \langle M^i\rangle_t^2 \leq 1/\langle M^i\rangle_{t-1} - 1/\langle M^i\rangle_t$ telescopes to a finite sum from the first index with $\langle M^i\rangle_t > 0$), so $|M^i_T| = o(A^i_T)$ and again $\log\rho^i_T = -A^i_T(1+o(1)) \to -\infty$. Thus every ratio $\rho^k_T$ converges a.s.\ in $[0, \infty)$, strictly positive exactly on $\{A^k_\infty < \infty\}$; the denominator $\sum_k \rho^k_T$ converges in $[1, \infty)$ (the $j^\dagger$ term equals $1$), so every share converges, with $s^i_\infty = \rho^i_\infty / \sum_k \rho^k_\infty > 0$ if and only if $A^i_\infty < \infty$. The interior and corner specializations follow from the two-sided comparisons above, summability implying $\alpha_i(t) \to \alpha^*$ since the terms of a convergent series vanish.
\end{proof}

In the degenerate limit $\delta_t \equiv \delta$ (outside Assumption~\ref{ass:stoch}) the argument collapses to that of Theorem~\ref{thm:exact}: the noise vanishes, $X_t \equiv 0$, and the deficit $A^i_T$ is the deterministic one.

\begin{corollary}[Survivors are as-if log-optimal]
\label{cor:asif}
A.s.\ on the survival event, $\frac{1}{T} A^i_T \to 0$: the survivor's realized strategy is asymptotically indistinguishable, in expected growth, from the Kelly rule, whatever the agent's information, beliefs, or adjustment process. For interior $\alpha^*$ the convergence is pointwise, $\alpha_i(t) \to \alpha^*$.
\end{corollary}

\begin{remark}[Idiosyncratic shocks: dominance survives, coexistence does not]
\label{rem:idio}
If instead each agent draws an independent $\delta^i_t$ from the common distribution, the drift comparison is unchanged and every strategy with $g(\alpha_i) < g(\alpha^*)$ is still dominated almost surely. But the survivor set itself is no longer stable: two agents both playing $\alpha^*$ have $\log(m^i_t/m^j_t)$ equal to a driftless random walk with positive variance, whose oscillation is unbounded, so each agent's share has $\liminf s = 0$ and \emph{nobody} survives in the sense of Definition~\ref{def:game}. Common shocks are thus essential for the coexistence of multiple agents playing the same (optimal) strategy with converging shares; idiosyncratic valorization noise instead produces permanent churning of individual capitals with only the population-level statement stable, which is one way to read the empirically robust dispersion of individual profit rates \citep{farjoun1983}. On the finer systematic/idiosyncratic distinction see \citet{brennanlo2011} and \citet{kogan2017}.
\end{remark}

\begin{remark}[Endogenous returns]
\label{rem:bottazzi}
The exogeneity of $\delta$ is load-bearing: with returns mediated by equilibrium prices that depend on the strategy distribution, endogenous investment rules generate multiplicity, path dependence, and persistent heterogeneity \citep{bottazzi2014}. The restriction isolates the pure differential-compounding mechanism, which is the mechanism the \emph{Charaktermaske} claim needs, from price-formation questions it does not need.
\end{remark}

The disposition selected under uncertainty deserves three sentences of interpretation before the corollary. The invariant object across regimes is not ``total reinvestment'' but \emph{log-optimality}: the survivor behaves as the personification of self-valorizing value under the constraint of survival, of which full reinvestment is the zero-risk limit. Under the advancement reading of $\alpha$ (Remark~\ref{rem:margins}, readings (a) and (c)), the interior Kelly fraction formalizes Marx's hoard and reserve fund as moments internal to the circuit, held not against the logic of valorization but because of it; the miser, ``a capitalist gone mad,'' fails not by hoarding but by hoarding \emph{everything}.\footnote{None of this touches Senior's ``abstinence'' apologetics, which Marx ridiculed: the theorems concern which dispositions toward an \emph{already-given} valorization regime survive its filter, not the origin of $\delta$, which in Marx's architecture lies in exploitation. Selection explains the mask, not the value.}

\section{The \emph{Charaktermaske} as a selection corollary}
\label{sec:mask}

\begin{corollary}[Character mask, filtering modality]
\label{cor:mask}
Under Theorem~\ref{thm:exact} (deterministic) or Theorem~\ref{thm:exact-stoch} (stochastic), the set of agents retaining non-negligible share consists, almost surely in the stochastic case, exactly of those whose cumulative growth deficit is finite: $\sum_t (1-\alpha_i(t)) < \infty$, respectively $\sum_t h(\alpha_i(t)) < \infty$. Survivors' strategies converge pointwise to the growth-optimal disposition ($\alpha \to 1$, resp.\ $\alpha \to \alpha^*$ for interior optima); convergence alone, without summability, is compatible with vanishing. On the survivor set, the ``sole driving force'' Marx attributes to the capitalist holds as realized behavior, whatever the agents' preferences, beliefs, or self-understanding, with no utility function written anywhere. What is derived is behavior, an as-if statement: the \emph{behavioral content} of the character mask under the filtering interpretation. Marx's further claim, that the objective content becomes the agent's own \emph{subjective purpose}, concerns internalization, which no filter delivers; it is registered with the other gaps in Section~\ref{sec:zwang}.
\end{corollary}

Three confrontations fix what this does and does not establish.

\emph{The ruin route: Gordon--Rosenthal.} The closest formal neighbor, \citet{gordon2003}, proves that a firm holding capital constant under stochastic profits is bankrupted almost surely, and presents this as a correction of Marx, read as attributing accumulation ``to the nature of the people who become capitalists.'' The model is sound; the reading inverts the original, since the \emph{Charaktermaske} is precisely Marx's anti-psychological device. Their mechanism (ruin of the individual firm under a fixed policy) and ours (filtering of a population of strategies) are the two modalities that Section~\ref{sec:marx} distinguished, formalized separately for the first time; Section~\ref{sec:zwang} argues the two together still fall short of the strong reading.

\emph{The econophysics baseline.} The statistical-mechanics tradition \citep{farjoun1983, cockshott2009, wright2005, scharfenaker2017} produces the best formal pictures of capitalist aggregates, but the behavioral rule is always an input: Wright's agents follow fixed stochastic spending rules, and class emerges as a \emph{position} (employer of a non-empty workforce), never as a \emph{disposition}. The present result is prior and complementary: it derives the rule those models feed in. In the physics idiom, they compute the ensemble given the microdynamics; we show why the microdynamics has the form it has.

\emph{The as-if tradition, inverted.} The theorem is not a vindication of Friedman. Selection does not favor \emph{profit} maximizers unconditionally: in \citet{dutta1999} the firm maximizing expected discounted dividends is ruined in finite time almost surely, and survivors retain more than maximization dictates. The selected criterion here is pathwise log-growth, for which the selection argument is a theorem rather than an analogy \citep[cf.][]{brennanlo2011}. What the filter installs in the survivor is the imperative of the capital, its self-expansion, not the imperative of the owner's consumption stream; this is exactly Marx's distinction between capital personified and the capitalist as private consumer, and it is why the \emph{Charaktermaske} could never be formalized as profit-maximization-as-if.

\section{What selection cannot deliver: the \emph{Zwang} program}
\label{sec:zwang}

The original aim of this inquiry was the strong compulsion thesis itself. The formalization shows why differential selection alone cannot deliver it: selection changes the composition of the population, but it never restricts the feasible action set of any given bearer, and compulsion, in the strong reading, is precisely a claim about feasible sets. Theorems~\ref{thm:exact} and~\ref{thm:exact-stoch} therefore identify both the foundation and the insufficiency of a selection account of the \emph{Charaktermaske}. In this model, the agent who stops reinvesting suffers exactly one consequence: its share converges to zero. Its absolute wealth still grows or at worst stagnates; it exits the capitalist function by dilution, keeping its holdings, with every $\alpha \in [0,1]$ as available to it on the last day as on the first. The features of the strong reading that filtering does not capture can now be stated precisely, which is the point: the hermeneutic dispute becomes a specification of two model classes. We present three ingredients; the first appears indispensable to any model of the strong reading, while the second and third are one natural architecture among several (identifiable agents with control-right transfers, acquisitions, and entry would serve as well), and we offer them as candidates, not as logical necessities.

\emph{Enforced payoffs.} The survival criterion is the analyst's, not the agents': nothing makes retaining share matter \emph{to} anyone. In the \emph{Zwang} reading the criterion is enforced structurally: positions are levered, obligations denominated forward, and the laggard faces liquidation by creditors, not dilution. Formalizing this means replacing the exogenous criterion with a constraint set (debt covenants, minimum-scale thresholds, governance) under which $\alpha \approx 1$ is the only feasible continuation, ex ante and for each agent.

\emph{Permutable bearers.} Our propositions quantify over agents; the bearer remains the grammatical subject. In the strong reading the subject is the capital and bearers are interchangeable labels, which calls for a mean-field description in which the state is the distribution of capital over positions and indices are permutable, as in a $\mu$-space description of indistinguishable particles.

\emph{Active recapture.} Filtering eliminates passively; the strong reading requires dissident capital to be \emph{re-absorbed}: the estate is bought, the under-valorized firm acquired, the retiring owner's stock redeployed. The natural formalism is a coalescence process of Smoluchowski type on capital positions, which is also the formal content of Marx's centralization of capital (Volume~I, ch.~25), untouched by the filtering model.

A fourth gap is subjective rather than structural: filtering delivers behavior, and the internalization Marx also asserts, the objective content become the agent's own purpose, requires mechanisms of socialization, learning, or self-selection into the bearer role that no selection theorem supplies.

The target is a conjecture-shaped program: \emph{given a valorization regime and a recapture mechanism, the law of motion of aggregate capital converges to full reinvestment of the surplus, independently of which bearers occupy which positions, with positions reassigned by coalescence}. Nothing here proves it; its distance from Theorems~\ref{thm:exact} and~\ref{thm:exact-stoch} is now exact.

Four published objections are answered by the delimitation itself. \citet{varoufakis2008} argues evolutionary models of capitalism are ``either insufficiently evolutionary or hopelessly indeterminate''; we claim no evolutionary model of capitalist history, one category in one modality under one bracketed regime. \citet{winter1964} and \citet{hodgson1994} object that selection does not license as-if maximization, and the underlying ``Alchian thesis'' is one Alchian himself did not subscribe to \citep{kay1995}, a debate examined at length by \citet{vromen1995}; the selected criterion here is pathwise log-growth, a theorem rather than an analogy, and the known equilibrium failure modes \citep{blume2006, bottazzi2014, dindo2019} are failures of the coupling between selection and price formation, absent here by construction. \citet{elster1983} qualified his own 1982 concession (no fixed maximand, Lamarckian imitation, non-independent environment); in this model the maximand is imposed by the regime, the environment is the exogenous $\delta$-process, and imitation only accelerates Proposition~\ref{prop:replicator}. \citet{richters2019} demarcate growth imperatives from growth drivers by the \emph{severity} of the consequence for the non-grower; our delimitation is orthogonal, by the \emph{modality of the mechanism} (ex-post filtering of a population versus ex-ante compulsion of each member), and both demarcations are needed. Finally, a caution about placement: it is tempting to enlist Heinrich's reading as the Marxological face of the filtering pole, but in \citet{heinrich2012} competition \emph{executes} an already-constituted form-determination rather than constituting the disposition by elimination; his position sits between the poles formalized here, and we claim no capture of it.

\section{Related results and the scope of the novelty claim}
\label{sec:related}

The mathematics is assembled from classical parts: growth-rate ordering from \citet{kelly1956}, \citet{breiman1961}, \citet{algoetcover1988}; the share-based survival concept from evolutionary finance \citep{blume1992, evstigneev2009, amir2013}; the martingale strong law from \citet{hallheyde1980}. A reader who files the theorems as ``Kelly, relabeled'' will get no argument about the proofs. The claim is about the statement, and it is threefold. \emph{The variable}: the closest antecedent is \citet{blume1992}, whose exogenous rules carry two components, a savings rule and a portfolio rule, and whose fitness characterization already implies that, portfolios held equal, the maximal-savings rule dominates in wealth share; the point is explicit in the authors' later survey \citep{blume2010}. The headline selection theorems of that literature are nonetheless proved controlling for the saving rate (the 2006 paper describes the 1992 model as having ``forced agents to have identical savings behavior''), and the patience-selection strand \citep{sandroni2000, blume2006, yan2008} endogenizes the margin only as a \emph{preference parameter} (discount factor, jointly with beliefs) among optimizing agents. Our deterministic dominance result (Theorem~\ref{thm:dominance}) is therefore, in substance, the degenerate case of the Blume--Easley fitness criterion with the temporary-equilibrium apparatus and the uncertainty removed, and we claim it as a statement, not a discovery. The invest-versus-hold margin has likewise entered the strategy space of evolutionary finance: \citet{drokin2020} place a bank account inside the asset-market game and derive an explicitly cash-holding survival strategy, and \citet{belkov2020} do the same for a risk-free asset; in both, however, the margin is selected through endogenous price impact, payoffs diluted by rivals' bids against an exogenous interest rate. What remains particular here is the reinvestment fraction as a \emph{strategy} chosen period by period, with no rule class and no preferences written anywhere, which is what the anti-psychological content of the \emph{Charaktermaske} requires. \emph{The mechanism}: patience selection and the Ramsey-conjecture results \citep{becker1980, bewley1982} run through equilibrium prices (the interest rate falls to the most patient household's rate; survival is characterized on Pareto-optimal allocations of economies with bounded aggregate endowment) and are known to fail under incompleteness \citep{blume2006, massari2013} or unbounded growth \citep{dindo2019}; the present mechanism is pure differential compounding with no prices and unbounded growth, precisely the regime the equilibrium results do not reach, and the regime that matches the object: Marx's competition among capitals is a race in accumulation, not an exchange equilibrium among consumption plans. \emph{The mode of convergence}: exact characterizations of vanishing and survival exist in the equilibrium literature, and two are close in spirit to Theorem~\ref{thm:exact}. \citet{massari2017} proves that in a complete-markets Arrow--Debreu economy a trader vanishes if and only if the ratio of its discounted beliefs to equilibrium prices degenerates, with the exact rate of consumption-share loss; \citet{easley2025} prove, for complete Arrow-security markets with endogenous prices and fully invested wealth, that an agent survives if and only if its cumulative log-wealth regret stays bounded against every rival, via the same telescoping identity that drives our proofs. Neither covers the present setting, and ours is not a corollary of theirs: both are stated relative to endogenous equilibrium prices, and they respectively presuppose utility-maximizing traders and exclude a cash position together with deterministic returns. Conversely, Theorems~\ref{thm:exact} and~\ref{thm:exact-stoch} are the price-free specialization of the same selection logic, with two small structural gains: the regret difference against the full reinvestor is monotone, so the survival dichotomy is clean, and the characterization lands on an economically named variable. The honest summary is the one we adopt: the mathematics specializes known wealth-share and bounded-regret selection principles to the reinvestment margin in a price-free regime; the contribution lies in identifying that margin as the formal content of the filtering reading of the \emph{Charaktermaske}, and in separating that reading from ex-ante structural compulsion.

The negative existence claim rests on a sweep conducted for this paper: the full OpenAlex citation graphs of \citet{kelly1956}, \citet{blume1992}, \citet{blume2006}, \citet{dutta1999} filtered against Marxian vocabulary in full text; title scans of the corresponding Semantic Scholar citation sets ($\approx$3,400 records); native searches of arXiv, SSRN, and PhilPapers; and German- and Portuguese-language searches covering the \emph{Charaktermaske} literature and its Brazilian reception. The nearest neighbors found are \citet{gordon2003} (ruin-based growth imperative, Section~\ref{sec:mask}), \citet{carissimo2024} (capital as a reinforcement-learning optimizer, no selection theory), \citet{palermo2017} (Marxian competition as coercion, no formal mechanism), and the \emph{Zwang} literature culminating in \citet{mau2023}, verified to contain no selection mechanism. On the philosophical side the Cohen--Elster--van Parijs debate supplied the program without the execution: van Parijs's taxonomy of evolutionary mechanisms \citep{vanparijs1981, vanparijs1982} is the closest programmatic anticipation, and, so far as we could verify against the available texts and contemporary reviews, it neither applies the selection mechanism to the capitalist's disposition nor touches the vocabulary of personification.
To our knowledge, the derivation of the personification thesis from a selection theorem, with the modal delimitation of Section~\ref{sec:zwang}, is made here for the first time; we would regard a genuine precedent as a welcome addition rather than a refutation. Table~\ref{tab:comparison} summarizes.

\begin{table}[ht]
\centering
\small
\begin{tabular}{@{}>{\raggedright\arraybackslash}p{3.3cm}>{\raggedright\arraybackslash}p{2.7cm}>{\raggedright\arraybackslash}p{2.9cm}>{\raggedright\arraybackslash}p{2.1cm}>{\raggedright\arraybackslash}p{2.8cm}@{}}
\toprule
 & \textbf{Selected object} & \textbf{Mechanism} & \textbf{Prices} & \textbf{Marx category} \\
\midrule
Kelly--Breiman; Algoet--Cover & betting/portfolio fraction & pathwise growth dominance & none & none \\
\addlinespace[2pt]
Blume--Easley 1992; evol.\ finance & savings + portfolio rules; headline theorems fix savings & share selection, market clearing & endogenous & none \\
\addlinespace[2pt]
Sandroni 2000; BE 2006; Yan 2008 & discount factor, beliefs & Pareto-optimal allocations, bounded endowment & endogenous & none \\
\addlinespace[2pt]
Becker 1980; Bewley 1982 & discount factor & interest-rate adjustment & endogenous & none \\
\addlinespace[2pt]
Dutta--Radner 1999 & withdrawal policy & ruin/absorption & partial & none \\
\addlinespace[2pt]
Gordon--Rosenthal 2003 & fixed policy compared & ruin under no-growth & none & growth imperative (psychologized) \\
\addlinespace[2pt]
Econophysics (Wright; F--M; S--F) & none (rules assumed) & statistical equilibrium & varies & class as position \\
\addlinespace[2pt]
Massari 2017; Easley et al.\ 2025 & beliefs; portfolios (regret) & exact vanishing/survival tests in equilibrium & endogenous & none \\
\addlinespace[2pt]
\textbf{This paper} & \textbf{reinvestment fraction as strategy} & \textbf{differential compounding; exact summability test} & \textbf{none (regime exogenous)} & \textbf{Charaktermaske, filtering modality; Zwang delimited} \\
\bottomrule
\end{tabular}
\caption{Positioning against the nearest formal literatures.}
\label{tab:comparison}
\end{table}

\section{Conclusion}
\label{sec:conclusion}

A category carried in dialectical prose since 1867 is, in its filtering modality, a corollary of an elementary selection theorem: survival with non-negligible share of social capital is, in a population containing the full-reinvestor type, exactly summable deviation from full reinvestment, and under stochastic valorization, against a log-optimal incumbent, the surviving disposition is Kelly log-optimality, the hoard recovered as an internal moment whenever downside risk is heavy. The same argument the as-if tradition uses to defend maximization delivers, made exact, the behavioral content of Marx's subject/object inversion, with one correction the formalization forces: the filter installs the growth imperative of the capital, not the profit imperative of the owner, and the two diverge \citep{dutta1999}. What the formalization does not show is fixed with equal precision: the strong reading, capital as automatic subject coercing every bearer ex ante, requires structurally enforced consequences above all, plausibly with permutable bearers and active recapture, and until such a model is built it remains a powerful interpretive claim without a mechanism. That delimitation is what the mathematics forced on an inquiry that set out to prove the stronger thesis; we record it as a result, not a concession. To the physics and economics reader, the paper offers a central category of Marx's social ontology as a fixed point of population dynamics; to the Marxological reader, evidence that formalization need not flatten the tradition's distinctions, since the most important of them, the modality of the compulsion, survives translation and becomes a well-posed open problem.

\vspace{1em}
\noindent\textbf{Competing interests.} None.


\end{document}